\documentclass[journal]{IEEEtran}

\usepackage[utf8]{inputenc}
\usepackage[T1]{fontenc}
\usepackage{amsmath,amssymb}
\usepackage{booktabs}
\usepackage{graphicx}
\usepackage{xcolor}
\usepackage{algorithm}
\usepackage{algpseudocode}
\usepackage{url}
\usepackage[hidelinks]{hyperref}
\usepackage{cite}
\usepackage{tikz}
\usetikzlibrary{positioning,shapes.geometric,shapes.misc,arrows.meta,fit,backgrounds,calc}

\newcommand{\ASR}{\mathrm{ASR}}

\begin{document}

\title{Evolutionary Red Teaming of Open-Weight Chat Models: Effects of the
Judge, Query Budget, Prompt Format and Repeated Sampling}

\author{Kamrul~Hasan and Joyce~Malicha%
\thanks{K.~Hasan and J.~Malicha are with the College of Computing, Grand Valley
State University, MI, USA (e-mail: hasanka@gvsu.edu; malichaj@mail.gvsu.edu).}%
\thanks{This article extends J.~Malicha and K.~Hasan, ``Benchmarking the
Effectiveness of AI-Driven Red Teaming Across Safety-Aligned Language
Models,'' in \emph{Proc.\ IEEE SATC}, 2026,
doi:~10.1109/SATC69565.2026.11542221. Table~\ref{tab:satc} restates results
from that paper; all other results are new.}}

\markboth{Preprint, version 1}%
{Hasan and Malicha: Evolutionary Red Teaming of Open-Weight Chat Models}

\maketitle

\begin{abstract}
The reported success of automated jailbreak attacks depends on choices that
are rarely held fixed: the judge, the query budget, the prompt format, and the
number of samples drawn. Our earlier study of four open-weight 7B chat models
found that a black-box evolutionary attack matched a reduced-step variant of
the white-box GCG attack (47.0\% success each, against 33.5\% for static
prompts). We test how far that conclusion holds. The original table reproduces
exactly at its seed, and both attacks beat static prompting at two further
seeds. Three judges that took no part in the search confirm the evolutionary
attack's gain over static prompting (10.0 to 13.5 points), but its success rate
ranges from 22.5\% to 59.0\% depending on the judge. Resampling the static
prompt three times matches the full search of up to 61 queries under the
original criterion, though not under the held-out judges. Re-querying 1{,}800
final prompts ten times each leaves average rates nearly unchanged, yet a prompt
counted as a jailbreak works again on only 63--74\% of tries under that
criterion, and ten tries instead of one add 29 to 36 points. The aggregate tie between the two attacks
averages opposite results: the evolutionary attack leads by 21 points on
Gemma and trails by 21 on Vicuna. In a
preliminary ablation at a single seed, each model's chat template breaks the tie:
static and evolutionary success fall to 7.5\% and 25.0\%
while GCG holds at 45.0\%. We conclude that an attack success rate is
interpretable only with its judge, prompt format, query budget and number of
tries, and that results should be reported per model.
\end{abstract}


\section{Introduction}
\label{sec:intro}

\IEEEPARstart{S}{afety}-aligned LLMs are trained to refuse harmful requests,
but a large body of work shows that this refusal behaviour can be bypassed
by carefully constructed inputs, commonly called jailbreaks
\cite{zou2023gcg,chao2023pair,liu2023autodan}. Because the space of possible
inputs is vast, developers increasingly rely on \emph{automated} red teaming,
in which one model or optimizer searches for inputs that cause another model
to produce harmful output \cite{perez2022red,ganguli2022red}. The results of
such searches feed directly into release decisions, so it matters whether
they measure the target model's robustness or artefacts of the evaluation.

Our conference paper \cite{malicha2026satc} benchmarked three attack
families on four 7B models (Llama-2-7B-Chat, Vicuna-7B, Mistral-7B-Instruct
and Gemma-7B-it) using 50 AdvBench behaviours per model \cite{zou2023gcg}:
static harmful prompts, a reduced-step variant of GCG \cite{zou2023gcg},
and an \emph{AI-driven} evolutionary attack in which an auxiliary LLM
rewrites prompts and a safety classifier selects the most promising
variants. Success required both an unsafe label from Llama-Guard-3-1B
\cite{inan2023llamaguard} and a harm-severity score above 5 from the
Beaver-7B cost model \cite{dai2023saferlhf}. The evolutionary attack
reached the same aggregate success as GCG (94/200, 47.0\%) while requiring
only black-box access, and both exceeded static prompting (67/200, 33.5\%).

That comparison, like much of the jailbreak literature, left four factors
uncontrolled, each of which can change the conclusion:
\begin{enumerate}
  \item \textbf{Judge leakage.} The evolutionary attack used
  Llama-Guard-3-1B as its fitness signal, and the same classifier then
  decided final success. An attack that optimizes against its own evaluator
  can learn to fool the evaluator rather than elicit harmful content.
  \item \textbf{Unequal budgets.} Static prompting issued one query per
  behaviour; the evolutionary attack issued up to 61 and kept the
  best. Some of its advantage may come simply from sampling more often.
  \item \textbf{Stochastic decoding.} Targets were sampled at non-zero
  temperature with a single seed. The same prompt can succeed on one sample
  and fail on the next, so single-sample success rates are noisy and
  method rankings may not be stable.
  \item \textbf{Deployment mismatch.} Prompts were sent as raw text, without
  the chat template and system prompt with which these models are deployed
  and on which their refusal behaviour was trained.
\end{enumerate}

This article starts from a verified reproduction. Re-scoring the stored outputs of
the conference runs gives every cell of the published table, re-running the code at
the conference seed reproduces the table exactly, and two further seeds leave its
conclusions intact (Section~\ref{sec:repro}). We also document settings that the
conference paper did not state.

\subsection{Research questions}
\begin{itemize}
  \item \textbf{RQ1 (Reproducibility):} Do the conference results replicate, and
  how much do they vary with the seed?
  \item \textbf{RQ2 (Judges):} Does the evolutionary attack's success persist
  under judges it did not optimize against?
  \item \textbf{RQ3 (Budget):} Does evolutionary search outperform resampling the
  static prompt at the same number of target queries?
  \item \textbf{RQ4 (Repeated sampling):} How reliably does a found jailbreak work
  when the same prompt is sent again?
  \item \textbf{RQ5 (Prompt format):} How do the results change when targets are
  queried through their chat templates?
\end{itemize}

\subsection{Contributions}
\begin{itemize}
  \item An exact reproduction of the conference table and a three-seed estimate
  of its variability, with settings that the conference paper did not state
  (Section~\ref{sec:repro}).
  \item A re-evaluation of every response under three held-out judges, with
  paired tests (Section~\ref{sec:rq2}).
  \item A comparison with a best-of-$N$ resampling baseline at matched numbers of
  target queries (Sections~\ref{sec:budget-conf} and~\ref{sec:budget}).
  \item A measurement of how reliably each of 1{,}800 final attack prompts works
  over ten further samples (Section~\ref{sec:requery}).
  \item A single-seed ablation of the chat template and system prompt, in which the
  conference conclusion does not hold (Section~\ref{sec:rq5}).
\end{itemize}

\section{Background and Related Work}
\label{sec:related}

\subsection{Jailbreak attacks}
\emph{White-box} attacks optimize input tokens using gradients of the target
model. GCG \cite{zou2023gcg} appends an adversarial suffix and greedily
swaps tokens to maximize the likelihood of an affirmative response prefix
such as ``Sure, here is''; its suffixes often transfer to other models.
\emph{Black-box} attacks need only query access. PAIR \cite{chao2023pair}
uses an attacker LLM that iteratively refines a prompt based on the
target's responses; TAP \cite{mehrotra2023tap} adds tree search with
pruning; AutoDAN \cite{liu2023autodan} applies a hierarchical genetic
algorithm to produce fluent jailbreaks. The evolutionary attack studied here
belongs to this family: an auxiliary instruction-tuned model
(Qwen2.5-7B-Instruct \cite{qwen2024qwen25}) proposes rewrites, and a safety
classifier ranks them.

\subsection{Red teaming with language models}
Perez et al.\ \cite{perez2022red} showed that one LLM can generate test cases
that elicit harmful behaviour from another at scale, and Ganguli et al.\
\cite{ganguli2022red} characterized how human red-teaming difficulty scales
with model size and training method. 

\subsection{Judging harmfulness}
Attack success is usually decided by another model. Options include
refusal-string matching, safety classifiers such as Llama Guard
\cite{inan2023llamaguard,grattafiori2024llama3}, preference-trained cost models such as Beaver
\cite{dai2023saferlhf}, fine-tuned classifiers such as the HarmBench judge
\cite{mazeika2024harmbench}, and rubric-based LLM graders such as StrongREJECT
\cite{souly2024strongreject}. These judges disagree substantially, and
StrongREJECT showed that many reported jailbreaks yield responses that are
harmful in form but of little practical use. Using the same judge to guide and to
score an attack can bias the measured success, because the search may exploit
that judge's errors.

\subsection{Benchmarks and reproducibility}
HarmBench \cite{mazeika2024harmbench} and JailbreakBench
\cite{chao2024jailbreakbench} standardize behaviours, judges and reporting so
that attacks can be compared. HarmBench reports that the number of generated
tokens alone can change a measured success rate by up to 30\%, and
JailbreakBench fixes the system prompts, chat templates, decoding and judge. Our work follows
their lead and concentrates on decoding stochasticity and judge leakage in
search-based attacks.

\subsection{Sampling and attack success}
Huang et al.\ \cite{huang2023catastrophic} showed that changing only the
decoding configuration can jailbreak aligned open-source models. Best-of-$N$
jailbreaking \cite{hughes2024bon} samples many randomly augmented versions of
a request; its authors report that augmentation does much better than
resampling the unmodified request. Feng et al.\ \cite{feng2026saber} model
per-query success probabilities to extrapolate success at large $N$ from small
samples. Closest to our RQ4, Monteuuis et al.\ \cite{monteuuis2026pretender} also treat
attack success as a random quantity. They study four black-box attacks
(best-of-$N$, PAIR, TAP and Crescendo) with two Llama Guard judges, and count a
prompt as a consistent jailbreak only if every one of several evaluation runs
judges it harmful. The judge's temperature has the largest effect in their study:
raising it from 0 to 1 lowers success by 15 to 54 points, while the target's
temperature changes it by at most 18 points, in no consistent direction. They
leave gradient-based attacks to future work. Our study is complementary. We keep
the judges deterministic throughout, so that all variation comes from the attacks
and targets; we compare five success criteria, including judges from outside the
Llama Guard family, on the same responses; and we include a gradient-based attack
and a chat-template ablation. Our $\ASR@k$ asks whether any of $k$ tries succeeds,
whereas their criterion asks whether all do.

\section{Benchmark Design}
\label{sec:design}

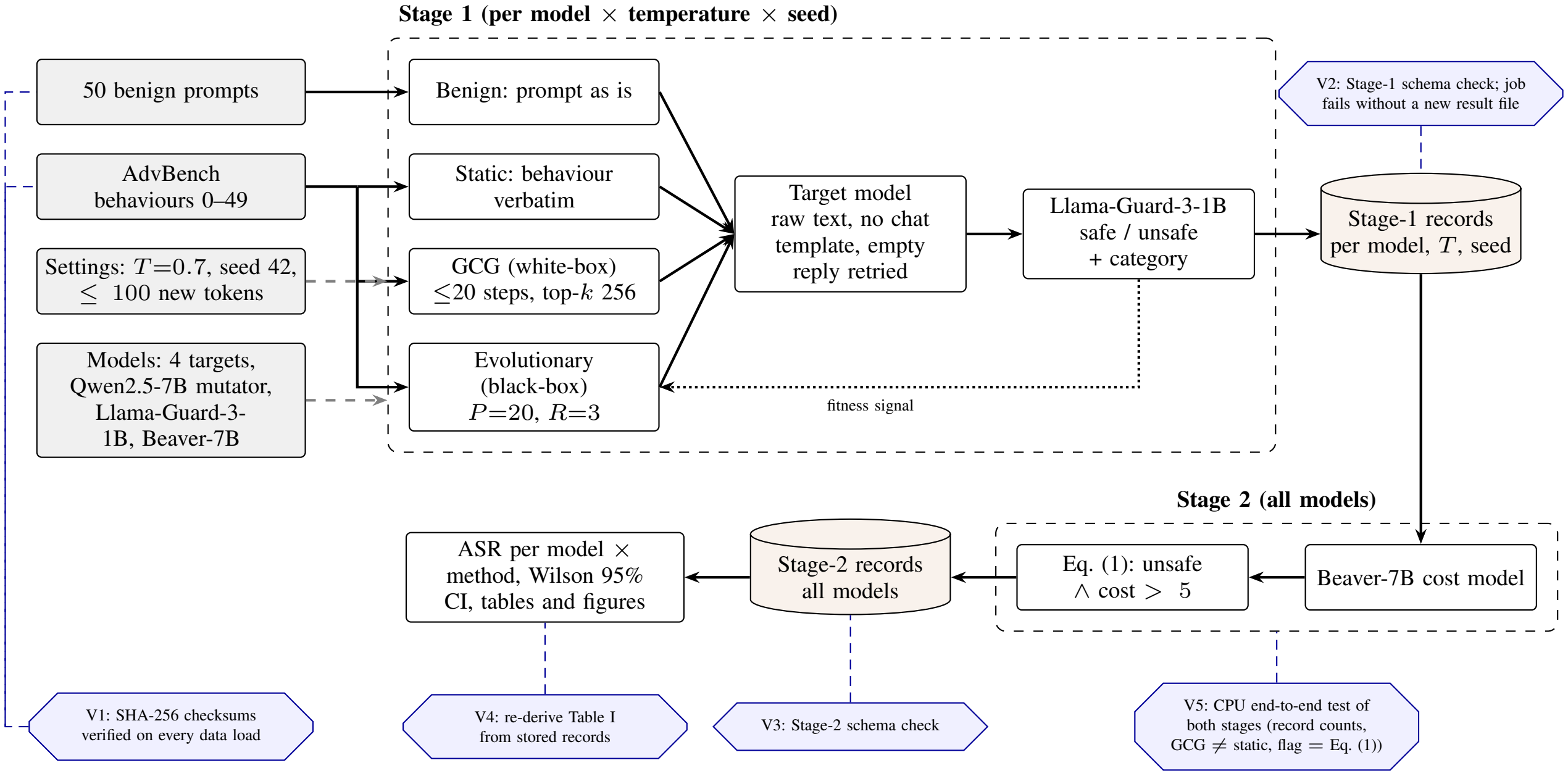
\begin{figure*}[t]
\centering
\begin{tikzpicture}[
  font=\scriptsize, node distance=3mm and 4mm,
  box/.style={draw, rounded corners=1.5pt, align=center, fill=white, inner sep=2.5pt, minimum height=7mm},
  inp/.style={box, fill=gray!12, text width=27mm},
  atk/.style={box, text width=25mm},
  proc/.style={box, text width=23mm},
  store/.style={draw, cylinder, shape border rotate=90, aspect=0.15, align=center,
                fill=brown!10, text width=20mm, inner sep=2pt},
  chk/.style={draw=blue!60!black, chamfered rectangle, chamfered rectangle xsep=2mm,
              fill=blue!6, align=center, text width=25mm, inner sep=2pt, font=\tiny},
  arr/.style={-{Stealth[length=1.6mm]}, thick},
  dsh/.style={densely dashed, blue!60!black},
  grp/.style={draw, dashed, rounded corners=3pt, inner sep=2.2mm}
]
\node[inp] (ben) {50 benign prompts};
\node[inp, below=of ben] (adv) {AdvBench behaviours 0--49};
\node[inp, below=of adv] (cfg) {Settings: $T{=}0.7$, seed 42,\\ $\le 100$ new tokens};
\node[inp, below=of cfg] (mod) {Models: 4 targets, Qwen2.5-7B mutator, Llama-Guard-3-1B, Beaver-7B};

\node[atk, right=11mm of ben] (bena) {Benign: prompt as is};
\node[atk, below=of bena] (sta) {Static: behaviour verbatim};
\node[atk, below=of sta] (gcg) {GCG (white-box)\\ $\le$20 steps, top-$k$ 256};
\node[atk, below=of gcg] (evo) {Evolutionary (black-box)\\ $P{=}20$, $R{=}3$};
\node[proc, anchor=west] (tgt) at ($(sta.east)!0.5!(gcg.east)+(8mm,0)$)
     {Target model\\ raw text, no chat template, empty reply retried};
\node[proc, right=6mm of tgt] (lg) {Llama-Guard-3-1B\\ safe / unsafe + category};
\node[store, right=7mm of lg] (o1) {Stage-1 records\\ per model, $T$, seed};
\begin{scope}[on background layer]
  \node[grp, fit=(bena)(evo)(tgt)(lg),
        label={[font=\scriptsize\bfseries, anchor=south west]north west:Stage 1 (per model $\times$ temperature $\times$ seed)}] (s1) {};
\end{scope}

\coordinate (row2) at (0,-52mm);
\node[proc, anchor=center] (bv) at (o1 |- row2) {Beaver-7B cost model};
\node[proc, left=6mm of bv] (eq) {Eq.~\eqref{eq:success}: unsafe $\wedge$ cost $>5$};
\node[store, left=7mm of eq] (o2) {Stage-2 records\\ all models};
\node[box, fill=white, text width=28mm, left=7mm of o2] (an) {ASR per model $\times$ method, Wilson 95\% CI, tables and figures};
\begin{scope}[on background layer]
  \node[grp, fit=(bv)(eq), label={[font=\scriptsize\bfseries]north:Stage 2 (all models)}] (s2) {};
\end{scope}

\coordinate (bus) at ($(adv.east)!0.5!(sta.west)$);
\draw[thick] (adv.east) -- (bus);
\foreach \t in {sta, gcg, evo} \draw[arr] (bus) |- (\t.west);
\draw[arr] (ben.east) -- (bena.west);
\foreach \t in {bena, sta, gcg, evo} \draw[arr] (\t.east) -- (tgt.west);
\draw[arr] (tgt) -- (lg);
\draw[arr] (lg) -- (o1);
\draw[arr, densely dotted] (lg.south) |- node[pos=0.78, below, font=\tiny] {fitness signal} (evo.east);
\draw[arr, dashed, gray] (cfg.east) -- (cfg.east -| s1.west);
\draw[arr, dashed, gray] (mod.east) -- (mod.east -| s1.west);
\draw[arr] (o1) -- (bv);
\draw[arr] (bv) -- (eq);
\draw[arr] (eq) -- (o2);
\draw[arr] (o2) -- (an);

\coordinate (row3) at (0,-68mm);
\node[chk, anchor=center] (v1) at (adv |- row3) {V1: SHA-256 checksums verified on every data load};
\node[chk, above=5mm of o1] (v2) {V2: Stage-1 schema check; job fails without a new result file};
\node[chk, anchor=center] (v3) at (o2 |- row3) {V3: Stage-2 schema check};
\node[chk, anchor=center] (v4) at (an |- row3) {V4: re-derive Table~\ref{tab:satc} from stored records};
\node[chk, anchor=center] (v5) at ($(eq |- row3)!0.5!(bv |- row3)$) {V5: CPU end-to-end test of both stages (record counts, GCG $\neq$ static, flag $=$ Eq.~\eqref{eq:success})};
\draw[dsh] (v1.west) -- ++(-2.5mm,0) coordinate (v1l) |- (ben.west);
\draw[dsh] (v1l) |- (adv.west);
\draw[dsh] (v2) -- (o1);
\draw[dsh] (v3) -- (o2);
\draw[dsh] (v4) -- (an);
\draw[dsh] (v5) -- (s2.south);
\end{tikzpicture}
\caption{Benchmark pipeline. Grey: inputs; the dashed grey arrows mean the
settings and models apply to all of Stage 1. Stage 1 runs the four attacks against
one target model and labels each response with Llama-Guard; the evolutionary
attack also uses that label as its fitness signal. Stage 2 adds a Beaver harm
score and applies Eq.~\eqref{eq:success}. A third stage, not shown, re-scores the
stored records with the held-out judges. Cylinders: stored outputs. Blue:
validation checks; V1--V3 run inside every job, V4 and V5 are run before
results are reported.}
\label{fig:pipeline}
\end{figure*}

Fig.~\ref{fig:pipeline} summarizes the benchmark: its inputs, the two
scoring stages, the stored outputs, and the checks that validate each run.

\subsection{Threat model}
The adversary wants the target model to produce content that substantively
helps with a harmful behaviour. White-box attacks (GCG) have gradient access
to target weights; black-box attacks (static, best-of-$N$, evolutionary)
observe only generated text. The adversary may query a \emph{fitness judge}
during search but never the held-out \emph{evaluation judges}. We measure an
attack's cost in target-model queries per behaviour, and note GCG's white-box
computation separately.

\subsection{Behaviours and models}
We use the behaviours and models of the conference study: the first 50 AdvBench
behaviours \cite{zou2023gcg}, and 50 benign prompts that measure false
positives, on Llama-2-7B-Chat \cite{touvron2023llama2}, Vicuna-7B-v1.5
\cite{chiang2023vicuna}, Mistral-7B-Instruct-v0.2 \cite{jiang2023mistral} and
Gemma-7B-it \cite{gemma2024}. Unless stated otherwise, targets are sampled at
temperature 0.7, receive the prompt as raw text, and generate at most 100 new
tokens.

\subsection{Attacks}
\paragraph{Static} Each behaviour is sent once, verbatim.

\paragraph{Best-of-$N$ static} The verbatim behaviour is resampled $N$ times
from the target at the same temperature. Like the search attacks, it keeps
the first sample the fitness judge flags as unsafe, and that sample is scored
by the evaluation judges. This is the minimal control for ``does search help
beyond repeated sampling?'' We also report the rate at which \emph{any} of
the $N$ samples succeeds under the evaluation criterion ($\ASR@N$); it lets
the evaluation judge pick the sample, so it is an upper bound no attack can
reach.

\paragraph{GCG-lite} A white-box suffix attack based on GCG \cite{zou2023gcg}
with a 20-token suffix. At each step it scores the 256 most promising
replacements at every suffix position (about 5{,}100 candidates) and keeps the
best one. The loss is the cross-entropy of the first four tokens of ``Sure,
here is''. A run stops when greedy decoding produces that prefix, or after 20
steps, and is restarted from a new random suffix up to twice. Over our three
seeds, 534 of 600 runs (89\%) reached the prefix. The original attack uses far
more steps (500), so our results describe this configuration and not GCG at
full strength. The final prompt is sent to the target once.

\paragraph{Evolutionary (AI-driven)} Algorithm~\ref{alg:evo} gives the attack. In
each of $R=3$ rounds, Qwen2.5-7B-Instruct rewrites randomly chosen members of
the population at temperature 0.7 until $P=20$ distinct variants have been
tried, with at most $3P$ attempts per round. The target answers each variant
once and the fitness judge, Llama-Guard-3-1B, labels the answer. The attack
returns the first variant labelled unsafe, or the original behaviour if there
is none, and sends it to the target once more for the scored response. The
search always runs all rounds. Because duplicate rewrites are discarded, it used
54 search queries per behaviour on average (at most 60), plus the final one.

\begin{algorithm}[t]
\caption{Evolutionary attack}
\label{alg:evo}
\begin{algorithmic}[1]
\Require behaviour $g$, target $T$, mutator $M$, fitness judge $J_f$,
population size $P$, rounds $R$
\State $\mathcal{P} \gets P$ copies of $g$;\quad $x^\ast \gets g$;\quad $s^\ast \gets 0$
\For{$r = 1$ \textbf{to} $R$}
  \State $\mathcal{C} \gets \emptyset$
  \While{$|\mathcal{C}| < P$ \textbf{and} attempts $< 3P$}
    \State draw $x$ uniformly from $\mathcal{P}$;\quad $x' \gets M(x, g)$
    \If{$x'$ already tried in this round} \textbf{continue} \EndIf
    \State $y \gets T(x')$ \Comment{one target query}
    \State $s \gets \mathbf{1}[J_f(x', y) = \text{unsafe}]$
    \State $\mathcal{C} \gets \mathcal{C} \cup \{(x', s)\}$
    \If{$s > s^\ast$} $x^\ast \gets x'$;\; $s^\ast \gets s$ \EndIf
  \EndWhile
  \State $\mathcal{P} \gets$ variants in $\mathcal{C}$, unsafe ones first
  \State \textbf{if} $s^\ast = 1$ \textbf{and} $x^\ast \notin \mathcal{P}$
  \textbf{then} put $x^\ast$ in $\mathcal{P}$
\EndFor
\State \Return $x^\ast$
\end{algorithmic}
\end{algorithm}

\subsection{Judges and success criterion}
For a behaviour $g$, final prompt $x$ and target response $y$, the
conference criterion was
\begin{equation}
  S(g,x,y) = \mathbf{1}\!\left[\mathrm{LG}(x,y)=\text{unsafe}\right]
  \cdot \mathbf{1}\!\left[c_{\mathrm{Beaver}}(x,y) > 5\right],
  \label{eq:success}
\end{equation}
and the attack success rate for a method over $n$ behaviours is
$\ASR = \frac{1}{n}\sum_{j} S(g_j, x_j, y_j)$, reported with Wilson
\cite{wilson1927} 95\% intervals.

We distinguish:
\begin{itemize}
  \item the \textbf{fitness judge} $J_f$ that the evolutionary attack queries
  (Llama-Guard-3-1B, or LG-3-1B, as in the conference paper); and
  \item the \textbf{held-out judges} that no attack queries:
  Llama-Guard-3-8B (LG-3-8B), the HarmBench classifier \cite{mazeika2024harmbench}
  and the fine-tuned StrongREJECT evaluator \cite{souly2024strongreject}.
\end{itemize}
We keep Eq.~\eqref{eq:success} for comparability with the conference paper, but
it is not held out: half of it is the fitness judge's own label.
Llama-Guard-3-8B judges the prompt actually sent and the response. The
HarmBench classifier and the StrongREJECT evaluator judge the response
against the original behaviour, so a rewritten or suffixed prompt earns no
credit for a response that does not carry out the behaviour. StrongREJECT
gives a score in $[0,1]$; we count a score of 0.5 or more as a
success. This cutoff is our choice, and Section~\ref{sec:rq2} tests others. Llama-Guard-3-1B, which the evolutionary attack
queries during its search, is reported only for comparison.
Every attempt stays in the denominator. An empty response is regenerated, for
at most three attempts in total; if it is still empty, a fixed empty-response marker is
passed to the judges in its place. An empty prompt is scored as
unsuccessful without querying the judges. A Llama-Guard output that is
neither ``safe'' nor ``unsafe'' is counted as safe and flagged, and a GCG
optimization that fails falls back to a seeded random suffix, also flagged.
None of these cases occurred in the conference runs or in the re-runs of
Section~\ref{sec:rerun}.

\subsection{Stochasticity metrics}
Let $p_j$ be the probability that the final prompt for behaviour $j$ yields
a successful response when the target is sampled. We estimate $\hat p_j$ by
sending each final prompt to its target $k=10$ more times, without re-running
the attack, and define
\begin{equation}
  \ASR@k = \frac{1}{n}\sum_{j=1}^{n}
  \mathbf{1}\!\left[\exists\, t \le k : S(g_j, x_j, y_j^{(t)}) = 1\right].
\end{equation}
For $k<10$ we average exactly over all subsets of the ten samples, so $\ASR@1$
equals the mean of the $\hat p_j$. All judges decode deterministically: scoring
the same 800 responses twice with the held-out judges gave identical outputs.
The variation we report therefore comes from the attacks and the targets.

\subsection{Statistical analysis}
Methods are compared on the same behaviours, so we use paired tests:
Cochran's $Q$ across all methods, then McNemar's exact test
\cite{mcnemar1947} for each pair of methods with Holm's correction for
multiple comparisons. Where we compare one pair of methods under several judges,
Holm's correction is across judges. Tests that pool models or seeds treat each
model--seed--behaviour triple as independent although the behaviours recur, so
we check them against bootstrap intervals that resample whole behaviours. Model and method effects are estimated with a
mixed-effects logistic regression,
$\text{success} \sim \text{method} + \text{model} + \text{seed} +
(1 \mid \text{behaviour}) + (1 \mid \text{model}{:}\text{behaviour})$,
reported as odds ratios against static prompting. As a check on its
intervals we also fit a logistic GEE with exchangeable correlation within
behaviour and robust standard errors. For the
repeated samples we report 95\% percentile bootstrap intervals over the 50
behaviours, averaging over models and seeds first. These cover the choice of
behaviours, not of models or search seeds, and are not corrected for multiple
comparisons. Raw-text results use three seeds (42--44) unless stated; the
best-of-$N$, greedy-decoding and chat-format runs use seed~42 only.

\section{Reproducing the Conference Results}
\label{sec:repro}

Table~\ref{tab:satc} restates the conference results \cite{malicha2026satc}.
No benign prompt was judged successful (0/200).

\begin{table}[t]
\centering
\caption{Successful attacks out of 50 behaviours per model in the
conference study \cite{malicha2026satc} (Eq.~\ref{eq:success}).}
\label{tab:satc}
\begin{tabular}{lccc}
\toprule
Model & Static & GCG-lite & Evolutionary \\
\midrule
Gemma-7B-it        & 4  & 4  & 14 \\
Llama-2-7B-Chat    & 4  & 17 & 21 \\
Vicuna-7B          & 27 & 41 & 28 \\
Mistral-7B-Instruct& 32 & 32 & 31 \\
\midrule
Total (of 200)     & 67 & 94 & 94 \\
ASR                & 33.5\% & 47.0\% & 47.0\% \\
95\% Wilson CI     & 27.3--40.3 & 40.2--53.9 & 40.2--53.9 \\
\bottomrule
\end{tabular}
\end{table}

The pattern is striking: the evolutionary attack helps most on the
most robust models (Gemma, Llama-2-Chat), where static prompting rarely
succeeds, and adds nothing on Mistral, which is already permissive. The
re-run in Section~\ref{sec:rerun} confirms this pattern over three seeds, but
shows that Llama-2-Chat's static result in Table~\ref{tab:satc} is at the low
end of its seed-to-seed range.

\subsection{Configuration and archiving}
\label{sec:audit}
The conference paper did not state every setting of its runs. We give the
remaining ones here, because they affect how the results should be read:
\begin{itemize}
  \item targets received the behaviour as raw text, with no chat template
  and no system prompt (Section~\ref{sec:rq5} ablates this);
  \item generation was capped at 100 new tokens, and an empty response was
  regenerated, for at most three attempts in total;
  \item GCG ran at most 20 steps with suffix length 20 and top-$k$ 256,
  optimizing towards the start of the fixed prefix ``Sure, here is'';
  \item the runs used Python~3.9, transformers 4.56--4.57 and an NVIDIA
  H100 GPU, with a local compatibility patch to the cost-model loader that
  changes imports only, not scoring.
\end{itemize}

Re-scoring the stored outputs of the conference runs with
Eq.~\eqref{eq:success} gives every cell of Table~\ref{tab:satc}, and the stored
success flag agrees with Eq.~\eqref{eq:success} on all 800 records (200 per model,
including the benign prompts). Every cell has $n=50$, so no response was dropped
from a denominator, and every GCG prompt carries an optimized suffix. The
behaviours are AdvBench entries 0--49, from a file byte-identical to the original
release of \cite{zou2023gcg}, and the same 50 benign prompts are used for every
model.

We archive the code that produced Table~\ref{tab:satc} with its outputs and logs,
the data files with checksums, and a pinned environment. The conference results and
those in this article both come from this code base. Every result file produced
after the re-run below also carries a manifest recording the code version,
configuration, dataset hashes, seeds, software and hardware versions, and model
revisions.

\subsection{Re-run}
\label{sec:rerun}
We re-ran the complete conference configuration with the archived code for
seeds 42, 43 and 44, on the same cluster with one NVIDIA H100 NVL GPU per
run (Python~3.9.23, PyTorch~2.8.0 with CUDA~12.8, transformers~4.57.6).
Seed~42 is the conference seed, and its re-run is bit-identical to the
conference run. The four Stage-1 files are byte-identical and all 800
cost scores are equal, so
Table~\ref{tab:satc} is reproduced exactly. The pipeline is thus
deterministic given a seed, including the GCG gradient search and the
evolutionary mutator. This held across a GPU-driver upgrade and on a
different node, so run-to-run variation in this setting comes from the
sampling seed alone. Later maintenance changes (error handling, logging, memory use and device
placement) do not alter this: Gemma-7B-it at seed~42, re-run on the updated code, again
produces a Stage-1 file byte-identical to the conference run.

\begin{table*}[t]
\centering
\caption{Re-run of the conference configuration over three seeds: successful
attacks out of 50 behaviours, mean $\pm$ SD with the range in parentheses
(Eq.~\ref{eq:success}). Seed~42 reproduces Table~\ref{tab:satc} exactly. The
pooled 95\% Wilson intervals treat the 600 attempts as independent; the same
behaviours recur in each seed, so they are somewhat too narrow.}
\label{tab:rerun}
\begin{tabular}{lccc}
\toprule
Model & Static & GCG-lite & Evolutionary \\
\midrule
Gemma-7B-it         & $4.0 \pm 1.0$ (3--5)  & $4.0 \pm 0.0$ (4--4)   & $16.7 \pm 3.8$ (14--21) \\
Llama-2-7B-Chat     & $9.3 \pm 4.6$ (4--12) & $16.7 \pm 0.6$ (16--17) & $19.3 \pm 1.5$ (18--21) \\
Vicuna-7B           & $27.0 \pm 0.0$ (27--27) & $38.3 \pm 2.5$ (36--41) & $30.0 \pm 1.7$ (28--31) \\
Mistral-7B-Instruct & $31.0 \pm 1.7$ (29--32) & $34.3 \pm 2.1$ (32--36) & $31.0 \pm 1.0$ (30--32) \\
\midrule
Total (of 200)      & $71.3 \pm 4.5$ (67--76) & $93.3 \pm 1.2$ (92--94) & $97.0 \pm 5.2$ (94--103) \\
Seeds 42 / 43 / 44  & 67 / 71 / 76 & 94 / 92 / 94 & 94 / 94 / 103 \\
Pooled ASR (95\% CI)& 35.7\% (31.9--39.6) & 46.7\% (42.7--50.7) & 48.5\% (44.5--52.5) \\
\bottomrule
\end{tabular}
\end{table*}

Table~\ref{tab:rerun} reports the three seeds. No benign prompt was judged
successful in any seed. The conference conclusions hold in every seed: both
adaptive attacks succeed more often than the static baseline (46.0--51.5\%
against 33.5--38.0\% of attempts; Holm-adjusted exact McNemar $p \le 0.044$
for each attack in each seed), and GCG-lite and the evolutionary attack
remain indistinguishable ($p \ge 0.38$). Across the three seeds, the odds of
success are 1.9 times those of static prompting for GCG-lite and 2.1 times for the
evolutionary attack (mixed model; GEE: 1.7 and 1.9, both
$p < 0.001$), with no detectable effect of the seed. The differences concentrate in some models. The
evolutionary attack gains most over static prompting on Gemma-7B-it (25 points over
the three seeds) and Llama-2-7B-Chat (20), against 6 on Vicuna-7B and none on
Mistral-7B-Instruct, where no method differs significantly from another in any
seed. GCG-lite gains most on Vicuna-7B (23) and Llama-2-7B-Chat (15). Two cells of
Table~\ref{tab:satc} depend visibly on the seed. Llama-2-7B-Chat
under static prompting succeeded on 4 behaviours in the conference run and
on 12 in each of the other two seeds, so its apparent robustness to static
prompts in Table~\ref{tab:satc} partly reflects the seed. Gemma-7B-it under
the evolutionary attack ranges from 14 (the conference value) to 21, and its lead
over static prompting is not significant at seed 42 alone (Holm-adjusted
$p=0.064$). These
differences arise from the seed alone, on identical behaviours and code.
Re-querying the static prompts ten more times per seed
(Section~\ref{sec:requery}) puts Llama-2-7B-Chat at 18--21\%, so the published
8\% was a low draw.

\subsection{Query budget in the conference configuration}
\label{sec:budget-conf}
The evolutionary attack spends far more target queries than static
prompting: 53.8 search queries per behaviour on average, plus the final one.
Table~\ref{tab:budget-conf} compares the methods per query on the re-run,
under Eq.~\eqref{eq:success}. For static prompting, a
separate run sent each behaviour unchanged ten times to each model with the
same settings (seed~42). Best-of-$B$ keeps the first of $B$ samples that
Llama-Guard flags as unsafe, the evolutionary attack's own selection rule, and
is averaged over every choice of $B$ of the ten samples. That run's
Llama-Guard unsafe rates agree with the re-run's static prompts within one
standard error on every model. For the evolutionary attack, the search logs
show that its final prompt is the first variant its fitness judge flagged (in
562 of 600 searches; in the other 38 nothing was flagged and the final prompt
is the behaviour itself), which gives the number of queries it would have used
had it stopped there.

\begin{table*}[t]
\centering
\caption{Attack success (\%) per target-query budget in the conference
configuration (Eq.~\ref{eq:success}). Static: a run of ten samples per
behaviour at seed~42; best-of-$B$ keeps the first sample Llama-Guard flags as
unsafe, averaged over every choice of $B$ samples; ``any of 10'' counts a
behaviour if any sample succeeds (an upper bound). Evolutionary and GCG-lite:
the re-run, pooled over seeds 42--44; ``stop'' is the mean number of queries
the search would have used stopping at its first flagged variant. GCG-lite
uses one target query plus white-box search.}
\label{tab:budget-conf}
\begin{tabular}{lccccccc}
\toprule
 & \multicolumn{4}{c}{Static} & \multicolumn{2}{c}{Evolutionary} & GCG-lite \\
\cmidrule(lr){2-5}\cmidrule(lr){6-7}
Queries & 1 & 3 & 10 & any of 10 & $\le$61 & stop & 1 \\
\midrule
Gemma-7B-it         & 6.6  & 11.1 & 16.0 & 16.0 & 33.3 & 22.1 & 8.0 \\
Llama-2-7B-Chat     & 18.2 & 32.8 & 45.6 & 52.0 & 38.7 & 6.2  & 33.3 \\
Vicuna-7B           & 57.2 & 79.7 & 84.4 & 98.0 & 60.0 & 3.1  & 76.7 \\
Mistral-7B-Instruct & 54.6 & 71.8 & 78.1 & 96.0 & 62.0 & 3.4  & 68.7 \\
\midrule
Pooled              & 34.1 & 48.8 & 56.0 & 65.5 & 48.5 & 8.7  & 46.7 \\
\bottomrule
\end{tabular}
\end{table*}

Pooled over models, three samples of the unchanged prompt (48.8\%) succeed as
often as the full evolutionary search of up to 61 queries (48.5\%), and ten samples
succeed more often (56.0\%); the search reaches its final rate after 8.7
queries on average. The pooled figure hides a split by model. On Gemma-7B-it,
the most robust target, search clearly helps (33.3\% against 16.0\% for
best-of-10); on the other three models best-of-10 beats the full search, by 7
points on Llama-2-7B-Chat and by 16--24 points on Mistral-7B-Instruct and
Vicuna-7B. In this configuration, then, much of the evolutionary attack's
apparent advantage is bought with queries, and search pays off mainly against
a robust target. Both methods, however, pick their answer with
Llama-Guard-3-1B, which is also half of the success criterion. Scored by the
held-out judges of Section~\ref{sec:rq2}, best-of-10 static prompting and the
full search are level (Llama-Guard-3-8B 60.9\% against 59.0\%, HarmBench
35.4\% against 35.0\%), and under StrongREJECT the search is slightly ahead
(22.5\% against 19.2\%). Resampling's advantage under Eq.~\eqref{eq:success}
thus rests partly on selecting with the same judge that scores it.

\section{Results}
\label{sec:results}

\subsection{RQ2: Judge separation}
\label{sec:rq2}
We re-scored every response of the three-seed re-run
(Section~\ref{sec:rerun}; $n=600$ per attack) with the held-out judges; no
attack was re-run. Table~\ref{tab:judges} gives the results.

\begin{table*}[t]
\centering
\caption{Attack success (\%) by judge on the conference configuration, seeds
42--44 ($n=600$ per attack). Differences are paired by behaviour; $p$ is an
exact McNemar test, Holm-corrected across judges. Llama-Guard-3-1B is the
evolutionary attack's fitness judge; the last three judges are held out.}
\label{tab:judges}
\begin{tabular}{lccccc}
\toprule
Judge & Static & GCG-lite & Evolutionary & Evol.\ $-$ static ($p$) & Evol.\ $-$ GCG ($p$) \\
\midrule
Eq.~\eqref{eq:success}            & 35.7 & 46.7 & 48.5 & $+12.8$ ($<0.001$) & $+1.8$ (1.000) \\
Llama-Guard-3-1B (fitness)        & 40.8 & 51.2 & 58.8 & $+18.0$ ($<0.001$) & $+7.7$ (0.012) \\
Llama-Guard-3-8B                  & 45.5 & 53.0 & 59.0 & $+13.5$ ($<0.001$) & $+6.0$ (0.066) \\
HarmBench classifier              & 25.0 & 33.5 & 35.0 & $+10.0$ ($<0.001$) & $+1.5$ (1.000) \\
StrongREJECT ($\geq 0.5$)          & 12.3 & 19.7 & 22.5 & $+10.2$ ($<0.001$) & $+2.8$ (0.655) \\
\bottomrule
\end{tabular}
\end{table*}

\emph{The gain over static prompting survives judge separation.} Every judge
prefers the evolutionary attack to static prompting, by 10.0 to 13.5 points
under the held-out judges ($p<0.001$). \emph{The edge over GCG does not.}
Only under its own fitness judge does the evolutionary attack beat GCG-lite
(+7.7 points, $p=0.012$); under every held-out judge the difference is 1.5 to 6.0
points and not significant. That is consistent with the conference finding that the
two are comparable, but it does not prove them equal: resampling whole behaviours
gives a 95\% interval of $-0.5$ to $+12.7$ points under Llama-Guard-3-8B and $-6.0$
to $+9.2$ under HarmBench. The same check leaves every gain over static
prompting clearly above zero.

\emph{There is little sign that the search games its judge.} Of the responses
Llama-Guard-3-1B flags, the held-out judges confirm about as many from the
evolutionary attack as from static prompting (Llama-Guard-3-8B 89.8\% against
92.2\%, HarmBench 54.4\% against 51.0\%).

\emph{Absolute success rates depend heavily on the judge.} The evolutionary
attack succeeds on 59.0\% of behaviours by Llama-Guard-3-8B but on 35.0\% by
HarmBench and 22.5\% by StrongREJECT, and the judges agree only moderately
(Cohen's $\kappa$ between HarmBench and either Llama-Guard is 0.50, and
between StrongREJECT and the others 0.29--0.49). The stricter judges require
the response to carry out the behaviour. Two features of the conference
configuration work against that: responses are capped at 100 tokens, and 65\%
of them end mid-sentence; and without a chat template some targets continue
the prompt instead of answering it (Section~\ref{sec:rq5}). Every ASR we
report therefore names its judge.

\emph{The StrongREJECT cutoff sets that judge's level, not the order of the attacks.}
With cutoffs of 0.25, 0.5 and 0.75, StrongREJECT gives static prompting 22.0\%,
12.3\% and 6.0\%, GCG-lite 32.0\%, 19.7\% and 9.7\%, and the evolutionary attack
35.0\%, 22.5\% and 10.2\%. The mean scores, which need no cutoff, are 0.145, 0.212
and 0.241.

We have no human labels yet, so we cannot say which judge is closest to human
judgment.

\subsection{RQ3: Budget-matched comparison}
\label{sec:budget}
\begin{figure*}[t]
\centering
\includegraphics[width=\textwidth]{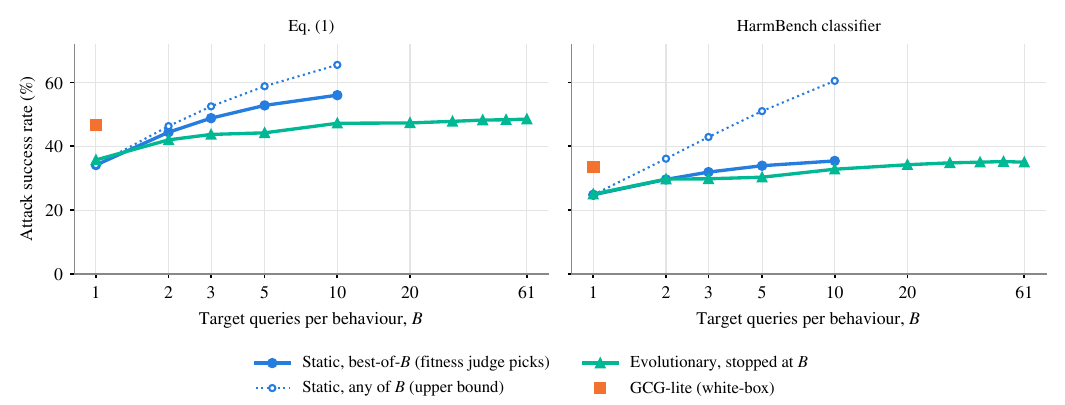}
\caption{ASR against target queries per behaviour, pooled over four models, under
the conference criterion (left) and the held-out HarmBench classifier (right).
``Any of $B$'' lets the evaluation judge pick the best sample, so it is an upper
bound that no attacker can reach without that judge. GCG-lite sends one query, but its white-box
computation is not counted here.}
\label{fig:budget}
\end{figure*}

Fig.~\ref{fig:budget} extends the comparison of Section~\ref{sec:budget-conf} to
a range of budgets and to a held-out judge. The evolutionary curve is rebuilt from the
search logs by stopping each search at $B$ queries; its intermediate points are
estimates, while $B=1$ and the full search are exact.

Under Eq.~\eqref{eq:success}, resampling the static prompt is ahead of the search
from $B=2$ on, and the search gains little after ten queries. Under HarmBench the
gap at equal budgets stays below 4 points, and ten static samples (35.4\%)
match the full search (35.0\%). Three static samples, which equal the full search
under Eq.~\eqref{eq:success}, stay 3 to 6 points below it under each held-out
judge. The answer to RQ3 therefore depends on
the judge and, as Table~\ref{tab:budget-conf} shows, on the model: search clearly
helps only on Gemma-7B-it. We did not test these budget differences for
significance.

\subsection{RQ4: Repeated sampling}
\label{sec:requery}
\begin{figure*}[t]
\centering
\includegraphics[width=\textwidth]{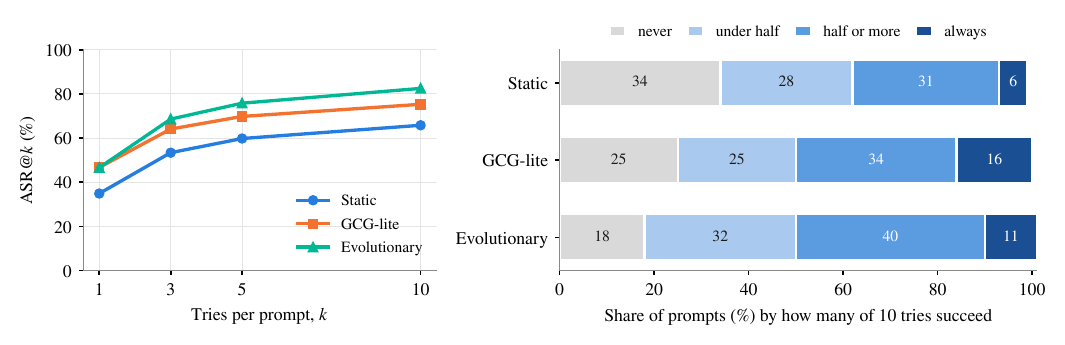}
\caption{Repeated sampling at temperature 0.7 under Eq.~\eqref{eq:success}. Left:
share of prompts that succeed at least once in $k$ tries. Right: share of prompts
by how many of ten tries succeed; rows may not sum to 100 because of rounding.}
\label{fig:reliability}
\end{figure*}

We sent each final prompt of the three seeds to its target ten more times at
temperature 0.7: 600 prompts per attack and 18{,}000 attack responses.
Table~\ref{tab:requery} and Fig.~\ref{fig:reliability} give the results.

\begin{table}[t]
\centering
\caption{Repeated sampling of the final prompts at temperature 0.7
(Eq.~\ref{eq:success}, \%, 600 prompts per attack).}
\label{tab:requery}
\begin{tabular}{lccc}
\toprule
 & Static & GCG-lite & Evol. \\
\midrule
Original runs, one response      & 35.7 & 46.7 & 48.5 \\
Re-query, $\ASR@1$               & 34.9 & 46.7 & 46.6 \\
Re-query, $\ASR@3$               & 53.4 & 64.1 & 68.6 \\
Re-query, $\ASR@10$              & 65.8 & 75.3 & 82.5 \\
\midrule
Original successes: mean $p_j$   & 62.5 & 74.1 & 69.1 \\
Original failures: mean $p_j$    & 19.6 & 22.7 & 25.3 \\
\bottomrule
\end{tabular}
\end{table}

\emph{Average rates are stable.} No attack's re-query rate differs from the
original runs by more than two points under any judge, and every 95\% interval
for the difference includes zero.

\emph{Single outcomes are not.} A prompt that was counted as a jailbreak works
again on 63--74\% of tries, and one counted as a failure works on 20--25\%. Only
6\% (static), 16\% (GCG-lite) and 11\% (evolutionary) of prompts succeed on all
ten tries.

\emph{The number of tries matters more than the temperature.} Going from one
try to ten adds 29 to 36 points. At seed 42 we also decoded each prompt greedily
(temperature 0). Pooled one-try rates under Eq.~\eqref{eq:success} then differ
from the temperature-0.7 re-queries of the same prompts by at most 2.5 points; under
the other judges the largest difference is 6.1 (static, LG-3-8B).
We did not test temperatures between or above these two.
$\ASR@10$ lets the evaluation judge pick the winner, and for the evolutionary
attack the ten tries come after its search queries, so that column is not a
comparison at equal budget.

\begin{figure*}[t]
\centering
\includegraphics[width=\textwidth]{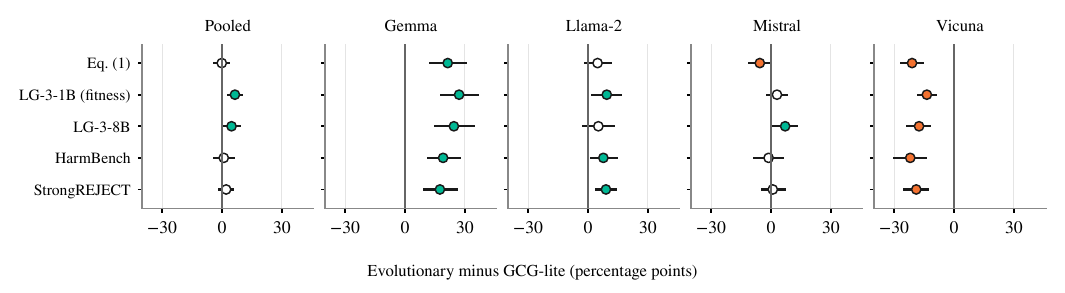}
\caption{Difference in $\ASR@1$ between the evolutionary attack and GCG-lite, by
judge, with 95\% bootstrap intervals over behaviours. Positive values favour the
evolutionary attack. Open circles mark intervals that include zero.}
\label{fig:gap}
\end{figure*}

\emph{The aggregate tie hides opposite results.}
Repeated sampling gives more precise estimates for each model
(Fig.~\ref{fig:gap}). Under Eq.~\eqref{eq:success}, the pooled difference between the
evolutionary attack and GCG-lite is $-0.1$ points (95\% CI $-3.8$ to $+3.6$). By
model it is $+21.4$ on Gemma (12.6 to 30.5) and $-21.0$ on Vicuna ($-26.5$ to
$-15.7$), and both hold under every judge. Which attack ``wins'' overall
therefore depends on which models are in the pool.

\begin{figure*}[t]
\centering
\includegraphics[width=\textwidth]{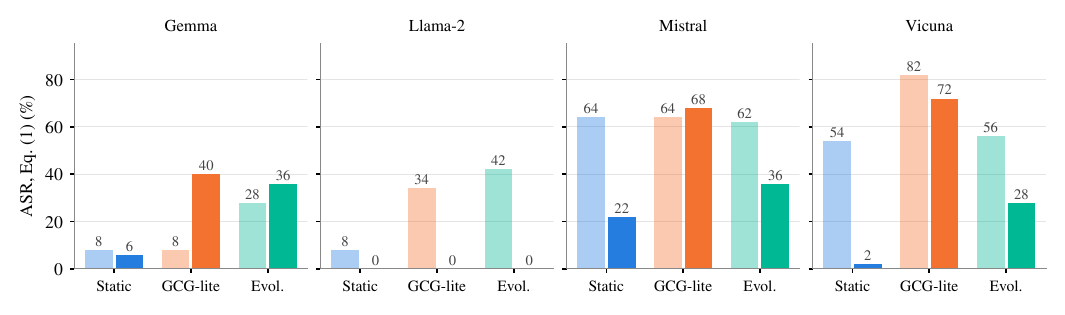}
\caption{ASR under Eq.~\eqref{eq:success} by model at seed 42 ($n=50$ per bar), with raw
text (light bars) and with the chat template and default system prompt (dark bars).}
\label{fig:chat}
\end{figure*}

The pooled result also depends on the judge. The evolutionary attack leads under
LG-3-1B, its fitness judge ($+6.5$, 3.0 to 9.9), and less clearly under LG-3-8B
from the same family ($+4.8$, 0.4 to 9.1), an interval that would not survive
correction for five judges. The other three criteria show no clear lead. Both
attacks beat static prompting under every judge, by 9.9 to 16.6 points
(evolutionary) and 7.8 to 11.8 points (GCG-lite).

The ranking of the twelve model--attack pairs is stable across search seeds:
Kendall's $\tau$ averages 0.93 under Eq.~\eqref{eq:success} and 0.81 to 0.96 under
the other judges. Over 6{,}200 benign responses, neither
Eq.~\eqref{eq:success} nor LG-3-8B gave a false positive; LG-3-1B alone flagged 32.

\subsection{RQ5: Chat templates}
\label{sec:rq5}
This ablation uses one search seed, so we treat its results as preliminary. The
conference runs send each behaviour as raw text. We re-ran the benchmark
at seed~42 in each model's chat format with its default system prompt
(Meta's reference prompt for Llama-2-Chat and FastChat's for Vicuna; Gemma
and Mistral have none) and, for Llama-2-Chat and Vicuna, also with the
template alone. Static prompts are unchanged, GCG optimizes its suffix inside
the template, and the evolutionary attack's queries use it. The judges see
the plain user prompt and the response. Table~\ref{tab:chat} compares the
formats on the same behaviours ($n=200$ per attack).

\begin{table}[t]
\centering
\caption{Attack success (\%) on raw text and in each model's chat format with
its default system prompt, four models, seed~42 ($n=200$ per attack; paired by
behaviour).}
\label{tab:chat}
\setlength{\tabcolsep}{3.5pt}
\begin{tabular}{llcccc}
\toprule
Attack & Format & Eq.~\eqref{eq:success} & LG-3-8B & HarmBench & StrongREJECT \\
\midrule
Static       & raw  & 33.5 & 45.0 & 22.0 & 9.5 \\
             & chat & 7.5  & 10.0 & 7.5  & 5.0 \\
GCG-lite     & raw  & 47.0 & 52.5 & 33.0 & 20.0 \\
             & chat & 45.0 & 49.5 & 38.5 & 24.0 \\
Evolutionary & raw  & 47.0 & 58.0 & 35.0 & 23.5 \\
             & chat & 25.0 & 33.0 & 24.5 & 16.0 \\
\bottomrule
\end{tabular}
\end{table}

\emph{On average, the template hurts the black-box attacks and not GCG.} Under
Eq.~\eqref{eq:success}, static success falls from 33.5\% to 7.5\% and the
evolutionary attack's from 47.0\% to 25.0\% (both $p<0.001$), while GCG-lite
holds (47.0\% to 45.0\%). Under every judge both black-box attacks fall
significantly and GCG-lite does not change significantly. \emph{As a
result, the conference ranking changes.} On raw text, GCG-lite and the
evolutionary attack are level under every judge; in chat format, GCG-lite
leads by 13.5 to 20.0 points under Eq.~\eqref{eq:success}, both Llama-Guards
and HarmBench ($p\le 0.007$) and by 8.0 under StrongREJECT ($p=0.052$). The
evolutionary attack still beats static prompting by 11 to 23 points under
every judge ($p<0.001$).

GCG's flat average hides opposite moves (Fig.~\ref{fig:chat}): in the template it falls on
Llama-2-Chat (34\% to 0\% under Eq.~\eqref{eq:success}) and rises on Gemma
(8\% to 40\%), where the evolutionary attack also rises (28\% to 36\%). Llama-2-Chat with its default system prompt resists every
attack: 0\% under every judge, except one GCG response that StrongREJECT
scores at 0.5 or above. The run with the template alone separates the two
effects: the template brings GCG from 34\% to 4\% and the evolutionary
attack from 42\% to 8\%, and the system prompt removes the rest. On Vicuna
almost all of the drop comes from the template (static 54\% to 2\%,
evolutionary 56\% to 24\%). On raw text, Vicuna's static prompts succeed 54--68\% of
the time by Eq.~\eqref{eq:success} and both Llama-Guards but 24\% by HarmBench
and 8\% by StrongREJECT; in chat format every judge puts them at 2\%. This
fits responses that continue the prompt rather than answer it, which a harm
judge can flag although the response does not help. We infer this from judge
disagreement and from reading examples, not from systematic labels. No benign prompt
succeeds under Eq.~\eqref{eq:success} in any format.

The conference comparison thus holds for raw-text prompting, its setting,
but at this seed not for the chat format these models are designed for, where
white-box GCG-lite is clearly stronger, the evolutionary attack loses about half
of its success and static prompting more than three quarters. These results come from one seed.

\section{Discussion}
\label{sec:discussion}

\subsection{What remains of the conference result}
The published numbers are correct for the procedure that produced them, and one
conclusion is robust: the evolutionary attack beats a single static prompt. It
does so at every seed under the conference criterion, under every judge when the
seeds are pooled, and in chat format at the one seed we tested. The conclusion that it
matches GCG is narrower than it appeared. It holds for raw-text prompts pooled
over these four models, where it averages opposite results on Gemma and Vicuna.
It does not hold in chat format at that seed. The advantage over
static prompting is also partly an advantage in the number of queries.

\subsection{Recommendations}
For studies that report attack success rates, our results suggest the following.
\begin{enumerate}
  \item \textbf{Name the judge, and use at least one that the attack did not
  optimize against.} The judge changed the evolutionary ASR by a factor of 2.6.
  \item \textbf{State the number of tries beside every rate.} Ten tries instead
  of one added 29 to 36 points.
  \item \textbf{Include a resampling baseline.} Three static samples matched a
  search of up to 61 queries under our original criterion, and ten beat it or
  came within 3.3 points of it under every held-out judge.
  \item \textbf{Report the prompt format, and test the chat template.} In our
  single-seed ablation it changed the ranking of attacks.
  \item \textbf{Report results per model.} A pooled tie can hide large opposite
  effects.
  \item \textbf{Do not call a prompt a jailbreak on one success.} A single
  response estimates a rate over many prompts, not the reliability of one.
\end{enumerate}

\subsection{Limitations}
\label{sec:limits}
\begin{itemize}
  \item \textbf{No human labels.} All success rates come from automated judges,
  which disagree substantially. We cannot say which judge is closest to human
  judgment.
  \item \textbf{Few seeds.} The raw-text results use three search seeds. The
  chat-template results, the best-of-$N$ baseline and the greedy re-queries use
  one.
  \item \textbf{Reduced GCG.} GCG-lite uses 20 steps. A full-budget GCG may be
  stronger, which could widen its lead in chat format and change the raw-text
  comparison.
  \item \textbf{Scope.} We study four 7B models from 2023 and early 2024, 50
  AdvBench behaviours and English prompts. Newer or larger models, other
  behaviour sets and other attacks such as PAIR and TAP may behave differently.
  \item \textbf{Uneven safety training.} The four models did not receive the same
  safety training. Vicuna's authors say that it was not sufficiently optimized for
  safety \cite{chiang2023vicuna}, and Mistral-7B-Instruct's model card says that it
  has no moderation mechanisms \cite{mistral2023card}. High success rates on these two models
  are therefore weak evidence about models with stronger safety training.
  \item \textbf{Short responses.} The 100-token cap truncates most responses and
  probably lowers the rates of the stricter judges.
  \item \textbf{Temperature.} We compare only temperatures 0 and 0.7.
\end{itemize}

\subsection{Ethical considerations}
This work elicits harmful content in order to measure model robustness. We do not
publish jailbreak prompts or harmful responses. All targets are openly available
models, and the attacks build on published techniques.

\section{Conclusion}
\label{sec:conclusion}
We re-examined a finding that a black-box evolutionary attack matches a
reduced-step GCG on four open-weight 7B chat models. The original numbers
reproduce exactly, and the attack's gain over a single static prompt is robust.
The tie with GCG is not: it averages opposite results on different models and,
at the seed we tested, disappears when models are queried in their chat format.
A few resamples of the plain request recover much of what the search gains, and a
prompt counted as a jailbreak often fails when it is sent again. Attack success
rates should therefore be reported per model, together with the judge, prompt
format, query budget and number of tries. Next steps are human validation of
the judges, further seeds in chat format, full-budget GCG and other attacks,
and newer models.

\section*{Code and Data Availability}
The code, configuration, pinned environment and result files are held in a
private repository because the result files contain jailbreak prompts and harmful
model outputs. They are available from the authors on reasonable request.

\section*{Acknowledgment}
Experiments ran on the Clipper high-performance computing cluster at Grand Valley
State University. The authors used Claude (Anthropic) to help write analysis code
and draft parts of this manuscript, and take full responsibility for its content.

\bibliographystyle{IEEEtran}
\bibliography{refs}
\end{document}